\pdfoutput=1
\documentclass[10pt,conference]{IEEEtran}
\usepackage[utf8]{inputenc}
\usepackage[T1]{fontenc}

\usepackage{textcomp}
\usepackage{amsmath,amssymb}
\usepackage{graphicx}
\usepackage{booktabs}
\usepackage{array}
\usepackage{url}
\usepackage{xcolor}
\usepackage{newunicodechar}
\usepackage{tikz}
\usetikzlibrary{positioning,arrows.meta,calc,fit,shapes.geometric,decorations.pathreplacing}
\usepackage[hidelinks]{hyperref}
\tikzset{
  pics/server/.style={code={
    \draw[okgray, thick, fill=white, rounded corners=1.5pt] (-0.42,-0.5) rectangle (0.42,0.5);
    \foreach \yy in {0.25,0.0,-0.25} {\draw[okgray!70] (-0.3,\yy) -- (0.16,\yy);}
    \fill[okgreen] (0.29,0.25) circle (0.045);
  }},
  pics/client/.style={code={
    \draw[okgray, thick, fill=white, rounded corners=1.5pt] (-0.5,-0.34) rectangle (0.5,0.34);
    \node[font=\fontsize{6.5}{6.5}\selectfont\ttfamily\bfseries, text=okgray] at (0,0.01) {>\_};
    \draw[okgray, thick] (-0.18,-0.34) -- (-0.26,-0.5) -- (0.26,-0.5) -- (0.18,-0.34);
  }},
  pics/bin/.style n args={2}{code={
    \draw[okgray, thick, fill=white] (-0.46,0.36) -- (-0.46,-0.32) .. controls (-0.46,-0.52) and (0.46,-0.52) .. (0.46,-0.32) -- (0.46,0.36);
    \draw[okgray, thick, fill=white] (0,0.36) ellipse (0.46 and 0.13);
    \foreach \i in {1,...,#2} {\fill[#1] ({-0.3+0.15*(\i-1)}, {-0.14+0.09*mod(\i,2)}) circle (0.06);}
  }},
  pics/magnifier/.style={code={
    \draw[okblue, line width=1.1pt, fill=white] (0,0) circle (0.27);
    \draw[okblue, line width=2.2pt, line cap=round] (0.2,-0.2) -- (0.46,-0.46);
  }},
  pics/chip/.style={code={
    \draw[okblue, thick, fill=okblue!8, rounded corners=1pt] (-0.34,-0.34) rectangle (0.34,0.34);
    \foreach \xx in {-0.18,0,0.18} {\draw[okblue] (\xx,0.34) -- (\xx,0.46); \draw[okblue] (\xx,-0.34) -- (\xx,-0.46);}
    \foreach \yy in {-0.18,0,0.18} {\draw[okblue] (-0.34,\yy) -- (-0.46,\yy); \draw[okblue] (0.34,\yy) -- (0.46,\yy);}
    \node[font=\fontsize{5.5}{6}\selectfont\bfseries, text=okblue] at (0,0) {LLM};
  }},
  pics/human/.style={code={
    \draw[okgray, thick, fill=white] (0,0.24) circle (0.13);
    \draw[okgray, thick, fill=white] (-0.28,-0.32) .. controls (-0.28,0.04) and (0.28,0.04) .. (0.28,-0.32) -- cycle;
  }},
  pics/tick/.style={code={\draw[okgreen, line width=1.5pt, line cap=round, line join=round] (-0.15,0.0) -- (-0.04,-0.12) -- (0.18,0.15);}},
  pics/cross/.style={code={\draw[okred, line width=1.5pt, line cap=round] (-0.12,-0.12) -- (0.12,0.12) (-0.12,0.12) -- (0.12,-0.12);}},
  pics/pause/.style={code={\draw[okgray, line width=2pt, line cap=round] (-0.07,-0.13) -- (-0.07,0.13) (0.07,-0.13) -- (0.07,0.13);}},
}

\definecolor{okgreen}{HTML}{009E73}   %
\definecolor{okred}{HTML}{B22222}     %
\definecolor{okblue}{HTML}{0072B2}    %
\definecolor{oksky}{HTML}{56B4E9}     %
\definecolor{okgray}{HTML}{4D4D4D}    %
\definecolor{panelfill}{HTML}{F2F2F2}
\definecolor{codebg}{HTML}{F6F6F4}

\newcommand{\finding}[1]{%
  \par\vspace{3pt}\noindent{\color{okgray!50}\rule{\columnwidth}{0.5pt}}\par\vspace{1.5pt}%
  \noindent{\small\textbf{Finding.} #1}\par\vspace{1.5pt}%
  \noindent{\color{okgray!50}\rule{\columnwidth}{0.5pt}}\par\vspace{3pt}}
\newunicodechar{×}{\ensuremath{\times}}
\newunicodechar{≈}{\ensuremath{\approx}}
\newunicodechar{≤}{\ensuremath{\le}}
\newunicodechar{≥}{\ensuremath{\ge}}
\newunicodechar{→}{\ensuremath{\rightarrow}}
\newunicodechar{↔}{\ensuremath{\leftrightarrow}}
\newunicodechar{—}{---}
\newunicodechar{–}{--}
\newunicodechar{’}{'}
\newunicodechar{“}{``}
\newunicodechar{”}{''}
\newunicodechar{§}{\S}
\newunicodechar{κ}{\ensuremath{\kappa}}

\newcommand{\pd}{\phantom{0}}
\newcommand{\sut}{Tether}

\AddToHookNext{shipout/background}{%
  \put(\dimexpr0.5\paperwidth\relax,\dimexpr20pt-\paperheight\relax){\makebox(0,0)[b]{%
    \parbox{516pt}{\centering\fontsize{6.5}{7.4}\selectfont
    This is the accepted version of a paper to appear in the proceedings of SANER 2027.
    \copyright{} 2027 IEEE. Personal use of this material is permitted. Permission from IEEE must be
    obtained for all other uses, in any current or future media, including reprinting/republishing this
    material for advertising or promotional purposes, creating new collective works, for resale or
    redistribution to servers or lists, or reuse of any copyrighted component of this work in other works.}}}}
\begin{document}
\title{Mapping REST API Parameters to Entity Sets\\for Referential-Validity Audits}
\author{%
  \IEEEauthorblockN{Tingshuo Miao, Asif Imtiaz Shaafi, Eunjee Song\textsuperscript{*}\thanks{This is the accepted version of a paper to appear in the proceedings of SANER 2027. \copyright{} 2027 IEEE. Personal use of this material is permitted. Permission from IEEE must be obtained for all other uses, in any current or future media, including reprinting/republishing this material for advertising or promotional purposes, creating new collective works, for resale or redistribution to servers or lists, or reuse of any copyrighted component of this work in other works.}}%
  \IEEEauthorblockA{%
    Department of Computer Science, Baylor University, Waco, TX, USA\\
    \{tingshuo\_miao2, asifimtiaz\_shaafi1, eunjee\_song\}@baylor.edu\\
    \textsuperscript{*}Corresponding author%
  }%
}
\maketitle

\begin{abstract}
A REST API can return success even when a requested entity does not exist. An existence audit checks identifiers against entities retrieved from the service, but first must determine which entity set each parameter references. A wrong mapping can cause the audit to incorrectly report existence.
We present \sut{}, our tool for this mapping task. A language model proposes an entity set, and a validator confirms the proposal using nested paths or a sample value that occurs only in the
proposed set. Unconfirmed proposals remain unmapped. The value check is sound under stated
assumptions; the path check is a structural heuristic whose errors we measure. With the method frozen before evaluation, 129 of 134 accepted mappings are correct on ten held-out systems and 115 of 117 on six production services deployed for testing. 
The incorrect mappings are non-reference fields mistaken for references; across 190 runs on 19 systems, no reference is mapped to the wrong entity set under the fixed model.  
Validation yields precision of
0.920--0.963 across nine models whose unvalidated proposals have precision of 0.403--0.948.
Rules using the same inputs achieve the model's recall but accept more non-references. 
Against the strongest rule-based alternative, designed after seeing failures on these systems, the model's advantage is small. The model declines to map 17 of the 24 non-references whose value lies in a single entity set.
\end{abstract}

\section{Introduction}
\label{sec:intro}

\begin{figure}[t]
\centering
\includegraphics[width=0.98\columnwidth,height=144.21858pt]{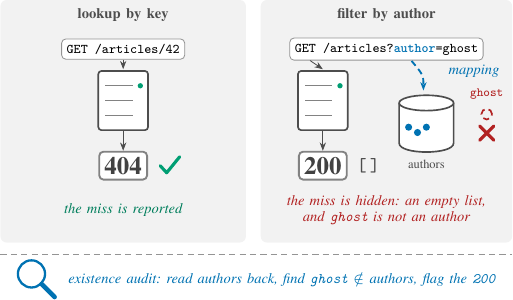}
\caption{Why an audit needs an entity mapping. Reading the authors distinguishes a missing author
from one with no articles, and the dashed arrow identifies the required mapping.}
\label{fig:motivation}
\end{figure}

REST API requests often refer to existing entities~\cite{restler}. An article query may name an author, and an
issue update may name a milestone. A successful response does not establish that these entities
exist. For example, \texttt{GET /articles?author=ghost} may return HTTP 200 with an empty list
both when the author is missing and when an existing author has no articles
(Fig.~\ref{fig:motivation}). A test that checks only the status or response schema cannot distinguish
these cases, nor can an availability metric computed from invocation-chain logs~\cite{miaosar}. A separate check must establish whether the author exists; the API contract then
determines whether a missing author is an error.

An \emph{existence audit} checks referential validity by retrieving entities from the service and
checking identifiers against them.
Entities of one kind, such as authors, form an \emph{entity set}. Checking \texttt{author=ghost}
requires the authors, not the articles returned by the query. A human normally supplies the audit
with a mapping from relevant operation parameters to their entity sets, endpoints that list those
entities, and evidence that reading them does not change the service.

This paper automates the parameter-to-entity-set mapping. Unlike the listing endpoints, the mapping must be supplied
for every relevant parameter of every operation. A wrong mapping can make the audit incorrectly
report that an entity exists: a value may be an article ID without being an author ID. Matching
parameter names alone is unreliable because the same name can refer to different entities across
operations~\cite{schemamatch}. API evolution also requires careful mapping maintenance:
renaming a field or adding a reference can invalidate a manually maintained mapping while leaving
the API operational. Section~\ref{sec:results-e2e} tests the method on three real interface changes.

REST test generators infer dependencies so that one operation can reuse another's output. An
audit mapping carries a different risk: a mistaken dependency can waste a request, while a
mistaken mapping can produce a false verdict. The mapping method should therefore leave a parameter
unmapped when evidence cannot confirm its target. Creation requests add another difficulty: a
parameter is a \emph{reference} only if its value identifies an existing entity, so the name given
to a new team is a non-reference even when it matches an existing entity set.

We developed \sut{}, a tool that maps API parameters to supplied entity sets. A language model,
fixed to \texttt{deepseek-v4-pro} at temperature zero, proposes an entity set or returns NONE if none is suitable. The validator accepts the proposal if the
parameter name matches a path variable and the set's listing path prefixes the
operation's path (\emph{path check}). Otherwise, it accepts the proposal if a sample value
occurs in that set and no other candidate set (\emph{membership check}). Proposals that pass neither check are unconfirmed and go to
human review, while parameters receiving NONE are neither audited nor sent for review. The model uses the same
prompt across services, without service-specific instructions.

Under the membership check, for example, \texttt{author=alice} supports a mapping to authors if \texttt{alice} occurs only in
that set in an instance populated with test data. The audit can then check a later \texttt{author=ghost}
against current authors. This inference is sound if the parameter is a reference, the sample
belongs to its true entity set, and all candidate sets, including the true set, are complete. The path check provides weaker
evidence because a set whose listing path prefixes the operation's path need not be the set the parameter references.

With the method frozen before evaluation, 129 of 134 accepted mappings are correct on ten held-out
systems and 115 of 117 on six production services. We also repeated the method ten times on each of these
sixteen systems and on three additional production services. Across these 190 runs on 19 systems, no
reference is mapped to the wrong entity set under the fixed model.
\sut{}'s errors instead come from treating non-reference fields as references: for example, the validator accepts
a mapping from a username field to users because the sample matches an existing username,
although the operation also accepts names that do not yet exist.

Our contributions are: (1) \sut{}, in which a language model proposes each
parameter's entity set, a path or membership check accepts the proposal, and unconfirmed
proposals go to review, together with a read-only safety gate using observed evidence to certify safe read operations (Section~\ref{sec:method}); (2) an evaluation of the method,
frozen before any held-out system was acquired, covering accuracy on ten held-out systems and six production
services, what the model adds over rules given the same evidence, particularly its ability to distinguish references from
non-references, the causes of its errors, audits driven by its mappings, and validation after three interface changes (Section~\ref{sec:results}); and (3) an artifact with the
implementation, frozen protocol, labels, and run records.

Section~\ref{sec:related} reviews related work; Section~\ref{sec:method} describes the method,
evaluation protocol, safety gate, and scoring; Section~\ref{sec:results} reports the results; and
Sections~\ref{sec:discussion} to~\ref{sec:conclusion} discuss the results, address threats to validity, and
conclude.
\section{Background and Related Work}
\label{sec:related}
\begin{figure*}[!t]
\centering
\includegraphics[width=\textwidth,height=101.22603pt]{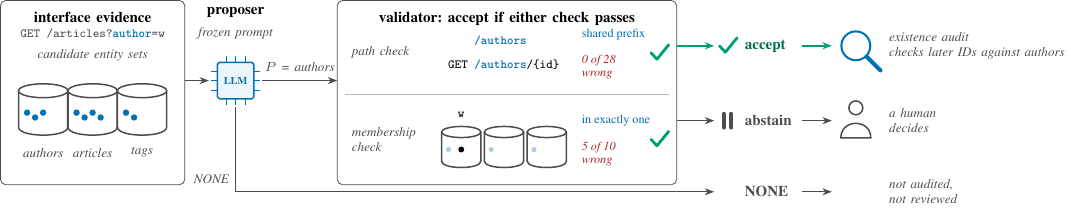}
\caption{Proposal and validation. The path check is drawn for an author route under the authors
listing, and the membership check for the article filter, whose sample value must belong only to the
proposed set. In the runs of Table~\ref{tab:heldout}, the fixed model makes no errors on the 28 ambiguous path configurations
(Section~\ref{sec:method-arch}), in which a wrong proposal would pass. It proposes a set for 5 of the 10 non-reference parameters whose value
occurs in exactly one set, and the membership check accepts all five (Section~\ref{sec:results-soundness}).}
\label{fig:pipeline}
\end{figure*}

\emph{When missing entities are errors.}
Referential integrity requires a reference to identify an existing entity~\cite{refint}, but REST
API contracts differ on whether a missing entity is an error. Zalando's guidelines allow empty collections to
return 200 and prescribe 404 for parameters that identify no existing entity~\cite{zalando_guidelines}.
GitLab's tree endpoint returned an empty list for a missing path, a behavior reported in
2017~\cite{gitlab_tree404}. A later change to 404 broke a client in 2023~\cite{pythongitlab2710},
and version 17.7 made the 404 the documented behavior~\cite{gitlab_repos_docs}.
Kubernetes deliberately allows bindings to roles that do not yet exist, so resources can be
created in either order~\cite{k8s_rbac_order}.

Reported defects include returning another user's data for a nonexistent
user~\cite{osm_dangling}, returning 500 for a collection under a missing parent before a fix to
404~\cite{gitlab_branches404}, and returning an empty identifier for a nonexistent ISSN before a
fix to 404~\cite{crossref_issn404}.

\emph{REST API test generation.}
REST test generators take OpenAPI descriptions~\cite{openapi} as
input~\cite{restsurvey,resteval,fuzzcompare,miaomapping}.
RESTler~\cite{restler}, EvoMaster~\cite{evomaster}, RESTest~\cite{restest},
RestTestGen~\cite{resttestgen}, Morest~\cite{morest}, MINER~\cite{miner} and
DeepREST~\cite{deeprest} add dependency or search strategies.
Schemathesis checks response schemas~\cite{schemathesis}, bBOXRT tests robustness with invalid
inputs~\cite{bboxrt}, and ARAT-RL prioritizes operations through
reinforcement learning~\cite{aratrl}. RESTGPT~\cite{restgpt} and NLP2REST~\cite{nlp2rest} enrich specifications from
natural-language text, and language models generate test inputs in
AutoRestTest~\cite{autoresttest} and LlamaRestTest~\cite{llamaresttest}. KAT~\cite{kat} uses a language
model to infer operation and parameter dependencies for test generation, and a 2026 preprint from
the same group validates inferred dependencies by execution~\cite{verifieddeps}. These approaches test for crashes, schema violations,
security rules~\cite{restlersec} or dependency handling.

\emph{REST API test oracles.}
AGORA~\cite{agora} and its successor~\cite{oraclegen} generate oracles from observed
invariants, while SATORI uses static specification analysis~\cite{satori}. They generate assertions over response content,
rather than the mappings required by an existence audit. An existence audit is a test
oracle~\cite{oracleproblem} with a metamorphic relation~\cite{metamorphic,mtrest}: where the
contract requires existence, an identifier emitted or accepted by an operation must occur in the
referenced entity set retrieved from the service. Our proposal-and-validation design follows
generate-and-verify approaches, including checked proof synthesis~\cite{baldur} and
solver-assisted reasoning~\cite{logiclm}.

\emph{Inferring entity mappings.}
Discovering unary inclusion dependencies from value sets is well studied~\cite{mind,binder,inddiscovery}, as is foreign-key discovery~\cite{rostinfk,zhangfk}.
Our membership check uses one observed value that occurs only in the proposed set, rather than
checking containment of an entire column, and accepts an audit mapping on that evidence under
explicit assumptions. Path structure and field names are also established dependency signals: EvoMaster uses
resource hierarchies~\cite{evomasterresource}, and RestTestGen matches producer field names
to consumer parameters~\cite{resttestgen}. CRUDinfer identifies CRUD roles from
responses~\cite{crudinfer}, and RESTSpecIT infers specifications using model-generated
request mutations~\cite{restspecit}.

\emph{Requirements specific to existence audits.}
The audit needs correct entity mappings, safe read operations and complete entity sets.
HTTP method names alone cannot establish safety~\cite{rfc9110}, so our safety gate
(Section~\ref{sec:method-gate}) first verifies that it can detect a known change, then judges a
read by its observed effect. Producer-consumer dependencies identify values that one
operation can supply to another, while the Inter-parameter Dependency Language constrains
parameters within one operation~\cite{idl}. Neither directly identifies the entity set needed
for an existence check. For example, a generator can reuse an author value from an
article response, but an existence audit needs the authors listing. A verified producer-field dependency~\cite{verifieddeps} can be converted
into an entity mapping when the producer lists one entity set and the field is that set's identifier. The
producer-consumer rule of Section~\ref{sec:results-baseline} applies this conversion to dependencies
inferred by name matching. ARTE obtains
parameter values from external knowledge bases~\cite{arte}, which do not identify the service's
own entities.
\section{Methodology}
\label{sec:method}

\subsection{Requirements on the mapping}
\label{sec:method-problem}
An existence audit checks whether a parameter's value identifies an entity in the expected entity
set. It reads that set through an endpoint that lists it, then reports EXISTS or
NONEXISTS. The
audit can check an emitted value or, as in Section~\ref{sec:results-e2e}, send a well-formed value
known to be absent and flag a success status. Such a response violates the contract only if the
operation requires the referenced entity to exist. A filter may allow an absent entity, so each
flag needs to be judged against the contract.

A wrong
mapping either misdirects a reference to the wrong entity set, which can make the audit report
EXISTS for an absent entity, or maps a non-reference, which can raise false alarms.
A false EXISTS hides a missing entity, so the first requirement is to avoid accepting a mapping that
could produce one, even at the cost of leaving parameters unmapped. Recall remains useful: among methods that meet
this requirement, we compare how many references each correctly maps and how many false alarms
it raises by treating non-references as references.

\subsection{Proposal and validation}
\label{sec:method-arch}
\sut{} separates proposal from validation (Fig.~\ref{fig:pipeline}). A language model proposes the
referenced entity set, and the validator accepts it only if a check on endpoint paths or captured values
supports it (Algorithm~\ref{alg:dispose}).

\begin{figure}[!b]
\renewcommand{\figurename}{Algorithm}%
\renewcommand{\thefigure}{1}%
\renewcommand{\theHfigure}{alg.1}%
\caption{Validation step for one proposal.}
\label{alg:dispose}
\centering
\begin{minipage}{0.96\columnwidth}
\footnotesize\setlength{\parindent}{0pt}
\hrule\vspace{2pt}
{\hangindent=3.2em\hangafter=1 \textbf{Input:} operation $o$, parameter $q$, observed value $w$
($\bot$ if none), proposal $P$, listings $L$, captured sets $V$. \textbf{Output:} an
accepted entity set, or ABSTAIN.\par}
\vspace{2pt}
{\hangindent=1.6em\hangafter=1 1:\ \ \textbf{if} $P = \mathrm{NONE}$ \textbf{then return} ABSTAIN (NONE)\par}
{\hangindent=1.6em\hangafter=1 2:\ \ \textbf{if} the name of $q$ is a path variable in the route template of $o$ \textbf{and} some
listing path of $P$ in $L$ is a prefix of that template \textbf{then return} ACCEPT $P$ \quad \mbox{(path check)}\par}
{\hangindent=1.6em\hangafter=1 3:\ \ \textbf{if} $w \neq \bot$ \textbf{and} $w \in V[P]$ \textbf{and}
$w \notin V[P']$ for every $P' \neq P$ \textbf{then return} ACCEPT $P$ \quad \mbox{(membership check)}\par}
{\hangindent=1.6em\hangafter=1 4:\ \ \textbf{return} ABSTAIN (unconfirmed)\par}
\vspace{2pt}\hrule
\end{minipage}
\end{figure}
\addtocounter{figure}{-1}

\emph{Proposal.}
The candidates are the entity sets listed by the endpoints the human supplies. Each parameter of
the audited operations is sent to the model in its own message of fixed form:
\par\vspace{1.5pt}
{\scriptsize\ttfamily\setlength{\parindent}{0pt}\noindent
System: \{system\}\\
Consuming operation: \{method\} \{path\}\\
Parameter: \{name\}\\
Candidate populations:\\
\hspace*{0.8em}- \{population\}: listed by \{endpoint\}, field \{field\}, samples \{values\}\\
Which population does this parameter's VALUE reference?\par}
\vspace{1.5pt}
\noindent
with one candidate line per entity set, which the frozen prompt calls a population, and with sample
values drawn from the captured set used by the validator. A fixed instruction, given in full in the artifact, tells the model to consider the path structure, the parameter name,
and the candidates' fields and values. It allows cross-service references and asks for JSON naming an
entity set or NONE when no listed entity set applies. Across systems the template and instruction are byte-identical, and only the supplied data
changes. Each call to \texttt{deepseek-v4-pro} uses temperature zero, JSON output and a limit of 3,000 output tokens that includes the model's reasoning, which is on by default. The primary runs took place between the freeze on 27 August 2026 and 3 September, and the repeat runs on 7 and 8 September.

\emph{Validation.}
The path check runs first and needs no sample value: it accepts the proposal when the parameter's
name is a path variable of the operation and a listing path of the proposed set prefixes the
operation's path. This path-variable condition keeps out body attributes whose names match no path
variable, because a body attribute under a collection path need not identify that collection's
entities. If the path check fails, the
membership check accepts the proposal when the observed sample value belongs to the proposed set and to no
other candidate set. A value that occurs in exactly one captured set has \emph{unique membership}.
The sample value $w$ comes from traffic we captured while populating or reading the instance
(Section~\ref{sec:method-protocol}) or from the route's documented default, so most non-references
have real sample values too. Each listing specifies
the identifier field used by the audit. The captured set holds each entity's identifier and the other unique keys
its listing exposes, such as names, slugs or emails, but membership selects an entity set, never a
field.
We derive the mapping on the populated instance, where reference sample values are known members
as the membership precondition requires, and reuse it on the state under audit. Unlike the method, the capture and audit scripts are not frozen.

A parameter can stay unmapped in three ways. NONE means the model proposed no applicable entity
set. An unconfirmed proposal names a set that validation did not accept. A failed model call
returns no proposal, so validation never runs on it. Unconfirmed proposals and failed calls enter
the review queue, and NONE outputs do not, so an incorrect NONE can leave a reference unreviewed.

The membership check is sound if the parameter is a reference, its sample value belongs to its
true entity set, and every captured set completely lists its entities, including the true set. No wrong set can be the only set
containing the value, because the true set also contains it. The third condition is a completeness requirement,
so we read each collection listing to its last page, and we cannot confirm completeness for an
entity set that is available only through POST. On the ten held-out and six production systems
of Section~\ref{sec:method-protocol}, every entity set has at most 13 members, fewer than its
listing's page size. Three systems lack a complete collection listing.
Streamer~\cite{sut_streamer} has none, so only the path check treats its single-account route
\texttt{GET /api/accounts/\{id\}} and the create routes of its other sets as listing paths, which
prefix four of its operations. Immich~\cite{sut_immich} lists its assets only by POST search. Their captured
sets contain only the values we inserted, so the six mappings that membership accepts on streamer
and the nine on Immich's asset set are conditional on that initial data.
Conduit~\cite{sut_conduit} follows the RealWorld specification, which has no users listing, so we
extract the authors embedded in article listings. This set can omit users without articles, but
every user we seeded wrote one. It is therefore complete on our instance, where conduit's five
correct mappings to users rely on it. The membership precondition fails when a non-reference or dangling-reference value occurs
in exactly one captured entity set. A proposal naming that set passes the membership check although the
value identifies no referenced entity. A login value that appears only in users, for example, passes
membership although its parameter may be an authentication input.

The path check is a structural filter without the same guarantee
(Section~\ref{sec:results-soundness}): it can accept a wrong set, and the evaluation counts every
such acceptance as an error. Two interface structures, which we call \emph{ambiguous path
configurations}, permit this error. A single
prefixing listing may describe an enclosing collection: \texttt{petId} in
\texttt{/owners/\{ownerId\}/\allowbreak pets/\{petId\}} references pets, although only owners has a prefixing
listing. Alternatively, two or more listing paths may prefix the operation containing a path
variable. In both cases, correctness depends on the model's proposal. A body attribute can still
pass the path check if its name matches a path variable.

\subsection{Held-out evaluation protocol}
\label{sec:method-protocol}
We developed the method on five systems, so their results are exploratory. Four come from EMB~\cite{emb}, a curated corpus of web and enterprise applications for testing
research (gestaohospital, scout-api, spring-ecommerce and blogapi), and the fifth is Robot
Shop~\cite{sut_robotshop}.
The work began under an earlier protocol, which we timestamped before its evaluation and include
in the artifact. Under that protocol, the mapping step of our earlier tool reached precision
0.375 on Robot Shop, the one system the protocol held out, so we added the proposal and validation
steps. We later added the path-variable condition after a wrong path acceptance on another
development system. We froze the revised
method before acquiring any of the systems below, which were its first unseen
systems~\cite{leakage,llmthreats}.

The ten held-out systems (Table~\ref{tab:heldout}) are public
GitHub projects that we cloned at a pinned commit after the freeze,
chosen for variety of framework and identifier type. The six production services are
Gitea~\cite{sut_gitea}, Vikunja~\cite{sut_vikunja}, Ghost~\cite{sut_ghost},
Mattermost~\cite{sut_mattermost}, Immich~\cite{sut_immich} and Directus~\cite{sut_directus}
(Table~\ref{tab:production}), deployed in our test environment, where we audit operations involving
selected entity relationships. Grafana~\cite{sut_grafana}, Metabase~\cite{sut_metabase} and
NocoDB~\cite{sut_nocodb}, three more production services registered with their thresholds
before deployment, enter only the repeat runs and the safety evaluation. We populate every instance through
the application's own endpoints, except petclinic~\cite{sut_petclinic}, which runs on its shipped
seed data.

The frozen method includes the prompt, validation code and model identifier. We hashed and externally
timestamped it, then verified it before every run. A system's items are the (operation, parameter)
pairs whose handler reads the parameter, excluding headers. A completeness check of the
handlers added missing parameters before the runs we report (Section~\ref{sec:results-human}). We
committed each system's labels before every run scored against them. The scoring engine and
thresholds are frozen with the method. Each of the ten held-out systems and six production services
has a primary run,
which the tables report, and ten repeat runs, which Section~\ref{sec:results-soundness} analyzes.

Ground truth follows each service's contract, OpenAPI description or route
definitions~\cite{openapi}. A reference identifies another entity, and a non-reference describes a field of the current
entity. A path-variable identifier references the same-named entity set.
A body or query field carrying a resource identifier references that resource's entity set.
Free text, pagination controls, creation attributes and authentication fields are non-references.
A language-model agent labeled every item under this labeling rule (147 references and 220 non-references
on the held-out systems), and an author and two language models re-derived the labels blind
(Section~\ref{sec:results-human}).

\subsection{The read-only safety gate}
\label{sec:method-gate}
\begin{figure}[t]
\centering
\includegraphics[width=\columnwidth,height=94.70422pt]{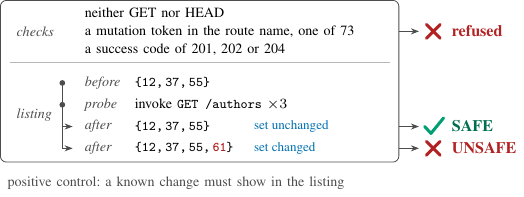}
\caption{Checking a read for side effects. Three checks can refuse it before any request,
and otherwise the gate compares the listing before and after three invocations.}
\label{fig:gate}
\end{figure}

The safety gate certifies a read operation as SAFE from observed evidence, not from its HTTP method
alone (Fig.~\ref{fig:gate}). It monitors one listing for each entity set it covers. The gate trusts
a listing only after two tests: the listing stays unchanged while nothing is written, and it reveals
a known change that we make once per entity set as a positive control. If a listing fails either
test, the gate certifies no read in that gate run, so every SAFE verdict rests on listings shown to
reveal a change.

Before any request, three checks can refuse an operation: it is not GET or HEAD, its route contains a
word beginning with one of 73 frozen mutation tokens, such as \texttt{post}, or its declared
response suggests a write, such as 204 No Content. For a read that passes these checks, the gate compares the identifier sets of the monitored
listings before and after three invocations of the read. SAFE requires unchanged sets and identical
responses from the three invocations, and a changed set or differing responses give UNSAFE. A SAFE verdict on a read that does change the service would be a \emph{false SAFE}. The gate
assigns each operation to its entity set and drops reads whose requests fail.

\subsection{Scoring}
\label{sec:method-scoring}
\emph{Metrics.} Precision is the fraction of accepted mappings that are correct.
Both error types, a misdirected reference and a mapped
non-reference, count against it, because either misleads the audit. We separately count references
mapped to the wrong entity set, the error targeted by our first requirement. Recall is the
fraction of references correctly mapped. Each system is scored separately for mapping and for
safety. Thresholds apply to point estimates, with a Wilson lower bound reported beside
precision~\cite{wilson,binomci}, and verdicts never use pooled rates~\cite{statsguide}.

\emph{Verdicts.} Each system receives the strongest verdict whose conditions it meets, under
thresholds registered before we acquired any held-out system. ASSISTED uses only the mapping component: it
requires at least ten references and mapping precision of at least 0.90, and a human reviews the accepted mappings and the
review queue before use. SUBSTITUTABLE needs both
components and also requires precision of at least 0.95, recall of at least 0.60, at least ten reads
of which at least one is certified SAFE, no false SAFE, and \emph{conclusion invariance}.
Conclusion invariance requires the audit to reach the same findings under inferred and manual mappings,
and we apply it per item: every accepted mapping must be correct (precision 1.000), so the audit acts only on correct
mappings. These verdicts grade the evidence in
this study: a new service has no ground-truth labels, so only the gate's safety certification
carries over to it.

\emph{Thresholds.} Google's Tricorder asks for fewer than ten
percent effective false positives in human-reviewed output and essentially none in output that
breaks the build~\cite{tricorder}, which we read as precision 0.90 and 0.95. The registered precision threshold of 0.95 and recall minimum of 0.60
lie within published results for the three inference tasks closest to ours~\cite{restruler,crudinfer,carving}.
\section{Results}
\label{sec:results}

We ask how accurately the method maps parameters on held-out systems (RQ1), what the model and
validator each contribute (RQ2), when validation accepts wrong mappings (RQ3), and whether the
mappings support audits and interface changes (RQ4). Table~\ref{tab:heldout} reports the primary
run on each of the ten held-out systems.

\begin{table*}[!t]
\centering
\caption{Primary results on held-out systems, one item per (operation, parameter) pair.}
\label{tab:heldout}
\footnotesize
\setlength{\tabcolsep}{2.6pt}
\begin{tabular}{@{}lllccccccrrrc@{}}
\toprule
& & & & \multicolumn{2}{c}{Accepted} & & \multicolumn{2}{c}{Confirmed by} & & & & \\
\cmidrule(lr){5-6}\cmidrule(lr){8-9}
System & Framework & Keys & References & correct & wrong & Unmapped & path & membership & Precision & 95\% lower & Recall & Clean \\
\midrule
petclinic~\cite{sut_petclinic} & Spring Boot  & int    & \pd{}30 & \pd{}23 & 2 & \pd{}7 & \pd{}21 & \pd{}4 & 0.920 & 0.750 & 0.767 & \pd{}0 \\
conduit~\cite{sut_conduit} & Node/Express & string & \pd{}15 & \pd{}15 & 3 & \pd{}0 & \pd{}\pd{}9 & \pd{}9 & 0.833 & 0.608 & 1.000 & \pd{}0 \\
m2m~\cite{sut_m2m} & Spring Boot  & int    & \pd{}12 & \pd{}11 & 0 & \pd{}1 & \pd{}11 & \pd{}0 & 1.000 & 0.741 & 0.917 & 10 \\
streamer~\cite{sut_streamer} & Spring Boot & UUID & \pd{}10 & \pd{}10 & 0 & \pd{}0 & \pd{}\pd{}4 & \pd{}6 & 1.000 & 0.722 & 1.000 & 10 \\
librarynet~\cite{sut_librarynet} & .NET/EF Core & UUID   & \pd{}22 & \pd{}22 & 0 & \pd{}0 & \pd{}15 & \pd{}7 & 1.000 & 0.851 & 1.000 & 10 \\
railsblog~\cite{sut_railsblog} & Rails        & int    & \pd{}14 & \pd{}14 & 0 & \pd{}0 & \pd{}14 & \pd{}0 & 1.000 & 0.785 & 1.000 & 10 \\
laravelblog~\cite{sut_laravelblog} & Laravel      & int    & \pd{}19 & \pd{}\pd{}9 & 0 & 10 & \pd{}\pd{}9 & \pd{}0 & 1.000 & 0.701 & 0.474 & 10 \\
recipemgr~\cite{sut_recipemgr} & Spring Boot  & int    & \pd{}\pd{}8 & \pd{}\pd{}8 & 0 & \pd{}0 & \pd{}\pd{}7 & \pd{}1 & 1.000 & 0.676 & 1.000 & 10 \\
gotodo~\cite{sut_gotodo} & Go/Gin       & int    & \pd{}\pd{}8 & \pd{}\pd{}8 & 0 & \pd{}0 & \pd{}\pd{}6 & \pd{}2 & 1.000 & 0.676 & 1.000 & 10 \\
authorbooks~\cite{sut_authorbooks} & FastAPI      & int    & \pd{}\pd{}9 & \pd{}\pd{}9 & 0 & \pd{}0 & \pd{}\pd{}6 & \pd{}3 & 1.000 & 0.701 & 1.000 & 10 \\
\midrule
all ten     &              &        & 147 & 129 & 5 & 18 & 102 & 32 & \multicolumn{4}{l}{counts for orientation: every rate is per system} \\
\bottomrule
\end{tabular}
\\[2pt]\parbox{0.98\textwidth}{\scriptsize Precision is over accepted mappings, with a Wilson lower bound. Clean counts error-free runs among ten repeats, excluding the primary run.}
\end{table*}

\subsection{Results on held-out systems}
\label{sec:results-heldout}
On ten held-out systems, the frozen method accepts 134 mappings, of which 129 are correct. It leaves
21 proposals (18 references and 3 non-references) for human review, and no reference receives NONE.
The path check accepts 102 of 102 correctly. The membership check accepts 27 of 32 correctly, and its five
errors involve non-references, for which the membership precondition does not hold.

Six of the ten systems meet the 0.90 precision threshold and the sample-size requirement.
Conduit's precision of 0.833 fails the 0.90 threshold, although its recall is perfect. Its three wrong mappings involve
non-references, so it has more accepted mappings than references. All ten of its repeat runs contain errors, and the worst accepts 19 mappings at precision 0.789. Three systems have only eight or nine references,
below the required ten. Streamer reaches ten only after the completeness check adds a parameter
missing from its first run.

Two review sets can be identified without ground-truth labels, and the smaller includes all five
wrong mappings. Reviewing every accepted mapping
and unconfirmed proposal involves 155 of 367 items. Reviewing
only the riskier acceptances and unconfirmed proposals involves 99 items: 65 accepted
mappings with unique membership, 24 accepted where two or more listing paths prefix the
operation, minus 11 in both groups, plus 21 unconfirmed proposals. Each parameter requires one model call, and validation requires none.

Small integers in bodies and paths account for 15 of the 18 unmapped held-out references
(Table~\ref{tab:strata}), including all ten of laravelblog's: their values occur in several entity sets, so membership cannot select
one, and the path check accepts only path variables. All hard-to-guess identifiers in queries and bodies are mapped. The method maps 106 of 110 path references on held-out systems and 76 of 84 on
production services. Most are confirmed by the path check, and some by membership. Of references with string keys, the method maps 10 of 12 in queries and 24 of 32 in bodies,
held-out and production together. All five held-out errors involve body attributes.
\begin{table}[t]
\centering
\caption{Primary results by parameter position and identifier type.}
\label{tab:strata}
\scriptsize
\setlength{\tabcolsep}{4pt}
\begin{tabular}{@{}llrr@{}}
\toprule
& & \multicolumn{2}{c}{correct of present} \\
\cmidrule(lr){3-4}
position & keys & held out & production \\
\midrule
path  & int    & 70 of 74 & \pd{}8 of 13 \\
path  & string & 17 of 17 & 63 of 66 \\
path  & hard-to-guess & 19 of 19 & \pd{}5 of \pd{}5 \\
query & int    & \pd{}1 of \pd{}1 & \\
query & string & \pd{}3 of \pd{}3 & \pd{}7 of \pd{}9 \\
query & hard-to-guess & \pd{}2 of \pd{}2 & \pd{}1 of \pd{}1 \\
body  & int    & \pd{}4 of 15 & \pd{}0 of \pd{}1 \\
body  & string & \pd{}2 of \pd{}5 & 22 of 27 \\
body  & hard-to-guess & 11 of 11 & \pd{}9 of \pd{}9 \\
\midrule
query & non-references & \pd{}0 of 20 & \pd{}0 of 17 \\
body  & non-references & \pd{}5 of 200 & \pd{}2 of 57 \\
\bottomrule
\end{tabular}
\\[2pt]\parbox{0.97\columnwidth}{\scriptsize Keys, read from the referenced set's captured values: int, all small integers;
hard-to-guess, all UUIDs, ObjectIds or 26-character identifiers; string, any other set, including
sets that mix identifiers with names. Non-reference rows count wrongly mapped non-references of those present.}
\end{table}
\finding{RQ1. On held-out systems, 129 of the frozen method's 134 accepted mappings are correct, and
129 of 147 references are mapped. No reference is mapped to the wrong entity set, and 21 of 367 items remain
unconfirmed for review.}

\subsection{Production services}
\label{sec:results-production}
On six production services, 115 of 117 accepted mappings are correct, and both errors involve an authentication field (Table~\ref{tab:production}). Reviewing every accepted mapping and the review queue
involves 132 of 205 items. Restricting review to the riskier acceptances and the queue
involves 121 items: 104 accepted mappings with unique membership and 10 accepted where two or more listing paths
prefix the operation, minus 8 in both groups, plus 13 unconfirmed proposals and Gitea's two failed model calls.
Two references, the filter parameters of Vikunja's task listing and Ghost's post listing, receive
NONE in all ten repeat runs, the only references to do so in 190 runs.
\begin{table}[t]
\centering
\caption{Six production services under the frozen method, labeled after the freeze.}
\label{tab:production}
\scriptsize
\setlength{\tabcolsep}{1.1pt}
\begin{tabular}{@{}llccccccc@{}}
\toprule
& & & \multicolumn{2}{c}{Confirmed by} & & & & \\
\cmidrule(lr){4-5}
Service & Keys & Refs & path & memb. & Wrong & Prec. & Rec. & Clean \\
\midrule
Gitea 1.22~\cite{sut_gitea} & int, name & 23 & \pd{}8 & \pd{}7 & 0 & 1.000 & 0.652 & 10 \\
Vikunja~\cite{sut_vikunja} & int & 13 & \pd{}7 & \pd{}0 & 0 & 1.000 & 0.538 & 10 \\
Ghost~\cite{sut_ghost} & objectid, slug & 14 & \pd{}8 & \pd{}4 & 0 & 1.000 & 0.857 & 10 \\
Mattermost~\cite{sut_mattermost} & 26-char, name & 28 & 17 & 11 & 0 & 1.000 & 1.000 & \pd{}3 \\
Immich~\cite{sut_immich} & UUID & 25 & 10 & 16 & 1 & 0.962 & 1.000 & \pd{}1 \\
Directus~\cite{sut_directus} & UUID & 28 & 14 & 15 & 1 & 0.966 & 1.000 & \pd{}0 \\
\bottomrule
\end{tabular}
\\[2pt]\parbox{0.97\columnwidth}{\scriptsize Wrong counts non-references mapped. Clean counts error-free runs among ten repeats,
excluding the primary run.
Grafana~\cite{sut_grafana}, Metabase~\cite{sut_metabase} and NocoDB~\cite{sut_nocodb} add 79 references and, in their worst-of-ten runs, 68 accepted mappings, 65 correct.}
\end{table}

Recall again depends on identifier type. Gitea and Vikunja use small integers that overlap across
collections. Membership therefore confirms only Gitea's name-based references, the path check handles
most path variables, and the remaining references stay unmapped. Two of Gitea's eight unmapped
references are the \texttt{owner} parameters of \texttt{GET} and \texttt{DELETE /repos/\{owner\}/\{repo\}},
whose model calls exhaust the token limit on reasoning. The other four services use distinct identifier sets
(Table~\ref{tab:production}), so membership can confirm mappings, and recall reaches 1.000 on
three of them. On the fourth, Ghost, validation rejects an incorrect model proposal for a post-slug lookup.

Three services have login parameters whose values also appear in the users listing. The model proposes users for Immich's and Directus's
\texttt{email} fields, and membership accepts both, a wrong mapping in each case. For Mattermost's
\texttt{login\_id}, the model returns NONE in the primary run and in three of the ten repeat runs.

\subsection{Contributions of the model and validator}
\label{sec:results-baseline}
\begin{figure*}[!t]
\centering
\includegraphics[width=0.90\textwidth,height=110.38792pt]{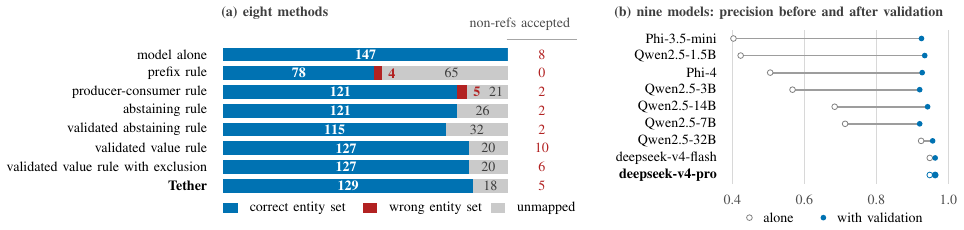}
\caption{(a) Eight methods on 147 held-out references. Red bars count references mapped to a wrong
entity set, and the right column counts mapped non-references. (b) Precision before
validation (open dots) and after validation (filled dots) for nine models.}
\label{fig:mechanism}
\end{figure*}

Fig.~\ref{fig:mechanism}(a)
compares \sut{} with seven methods: the model alone, which accepts every proposal; the prefix rule,
the producer-consumer rule and the abstaining rule, which use no model; and three validated rules,
the same abstaining rule and two value rules, whose proposals pass through the frozen validator. Comparisons below use point estimates unless a
statistical test is named.

\emph{Effect of validation.}
Accepting every proposal of the fixed model maps all 147 held-out references to the right entity
set and also maps 8 non-references. Validation removes 3 of those non-references and moves 18
references to the review queue as unconfirmed proposals. All 18 stay in the queue, because only a
NONE output drops a reference from review, and no held-out reference receives one. Against an adversarial proposer,
validation rejects 348 of 380 proposals (Section~\ref{sec:results-soundness}). Across the nine models of
Fig.~\ref{fig:mechanism}(b), under the same frozen prompt and validation, proposal precision
spans 0.403 to 0.948 and becomes 0.920 to 0.963 after validation. Recall moves with the proposer
from 0.673 to 0.878, and seven of the nine clear the producer-consumer rule's recall of 0.823. Two
further models, Qwen2.5-0.5B and Mistral-7B, never met the required output format. Read leniently,
with a bare entity-set name taken as the proposal, Qwen2.5-0.5B proposes a wrong entity set for 51 of 147
references and Mistral-7B for none. To test validation on actual model errors, we pool the nine
models, a run of the fixed model with the operation removed from its prompt, and Qwen2.5-0.5B
read leniently. They propose a wrong entity set for a reference 96 times, and validation rejects
78 of these (28 of the 36 made by the nine models). All 18 accepted errors lie in ambiguous path
configurations (Section~\ref{sec:results-soundness}). The unmapped references are validation's
limit, not the proposer's: across the eight alternative models and the two excluded models, the
union of accepted references remains the same 129.

\emph{Comparison with dependency rules.}
The producer-consumer rule reimplements the heuristic of RESTler~\cite{restler} and
RestTestGen~\cite{resttestgen}, which matches response-field names to input parameters and which
Morest~\cite{morest} repairs with execution feedback. The rule also uses the path to
identify the entity set of a path variable, and reaches precision 0.945 and recall 0.823 on the ten
held-out systems. Its seven errors comprise five references mapped to wrong entity sets and two mapped
non-references. The prefix rule maps a path variable to the set whose listing prefixes the
operation. It reaches precision 0.951 and recall 0.531, with
four errors involving enclosing collections. It maps nothing on conduit: twelve of fifteen
references are path variables, but two listing paths prefix every article path.

When a parameter's name matches several entity sets, the producer-consumer rule takes the first in
an order it leaves unspecified. Over two thousand random orders, its precision ranges from 0.945 to
0.984, and our order gives the lower endpoint, so we also evaluate the abstaining rule, which
abstains on such ambiguous names. The abstaining rule misdirects no reference and leaves 26
unmapped, versus \sut{}'s 18. As point estimates, the abstaining rule's precision is higher, 121 of
123 versus 129 of 134, and \sut{}'s recall is higher, 129 versus 121. Neither difference separates
the methods: two errors versus five are too few, and neither McNemar's test ($p = 0.12$) nor the
system-level sign test (five wins, one loss, four ties; $p = 0.22$) distinguishes recall.

On production services, the abstaining rule maps Gitea's \texttt{owner} to repos, which misdirects two
references. It reaches recall 0.733 versus \sut{}'s 0.878 (96 versus 115
of 131), at precision 0.980. Validation rejects that proposal from any proposer, so
the validated abstaining rule does not make these errors. Across 131 references,
\sut{} gains 30 and loses 11 against the abstaining rule (McNemar $p = 0.004$). Across services it wins four
and loses two, which the sign test does not distinguish ($p = 0.69$).

\emph{Rules using the same evidence as validation.}
We next replace the model with three rule-based proposers in front of the same frozen validator
(Fig.~\ref{fig:mechanism}(a)).
The validated abstaining rule correctly maps 115 of 147 held-out references at precision
0.983 (\sut{}: 129 at 0.963), and 85 of 131 production references at 1.000 (\sut{}: 115).
Validation rejects correct rule proposals involving small integers, six on held-out systems and eleven on Gitea and Vikunja, which the model also
leaves unmapped. The model gains 14 held-out and 30 production references over this
rule and loses none (held-out McNemar $p = 0.0001$; by system, six wins to none and five to none with one tie).
This rule's two wrong mappings are conduit's \texttt{username} fields, which membership accepts whenever
a proposer names users.

Membership confirms 37 of these 44 (14 + 30), so the same value evidence could itself
propose mappings. The validated value rule uses the abstaining rule's answer when
available. Otherwise it selects the only set containing the sample value, or abstains if there
is no unique match. Without the abstaining rule, the membership check alone maps 60 held-out and
107 production references. The validated value rule misdirects no reference and maps 127 of the 129 held-out
references mapped by \sut{}. On production it maps 118 versus 115, including three left unmapped by
the model, two of which receive NONE. Thus rules with the same inputs can
reach the model's recall. However, they map every non-reference with unique membership, 10
held-out and 14 production, such as creation attributes and login credentials.
The model returns NONE for 17 of these 24 (95\% Wilson interval 0.51--0.85), and membership would accept proposals naming their
matching sets.
The validated value rule's precision is 0.927 on held-out and 0.894 on production systems, versus
\sut{}'s 0.963 and 0.983. It falls below 0.90 on petclinic, conduit, Mattermost, Immich and Directus, while the model passes four of
these five.
\looseness=-1

Fifteen of the 24 non-references are write-body attributes
under the listing path of the set containing their values. The path-variable condition stops the
path check from accepting them, but the membership check still can. The validated value rule with
exclusion rejects this configuration.
We designed the exclusion, and the value rule itself, after observing failures on these systems,
so the rule has information the frozen method lacked. The rule also rejects seven genuine production
references in the same configuration, such as \texttt{parent} and \texttt{ids}, which the model
maps. It correctly maps 127 and 111 references at precision 0.955 and 0.974.
The remaining nine non-reference errors involve logins or writes whose entity set is listed
under another path. The model therefore retains six more references (129 and 115 against 127 and 111, McNemar $p = 0.50$ and $0.34$) and makes two
fewer wrong mappings (7 against 9) than this rule, the rule-based alternative with the highest F1.
Across ten runs, it always maps more correct references and never more non-references than the
rule. It distinguishes \texttt{parent} on \texttt{POST /folders},
which references an existing folder, from \texttt{name} on \texttt{POST /teams}, which names a
new team.
\looseness=-1
\finding{RQ2. Validation narrows the precision range across nine models from 0.403--0.948 to
0.920--0.963.
Across both evaluation sets, rules using the same values match model recall but map all 24
non-references with unique membership, of which the model returns NONE for 17 (95\% Wilson interval 0.51--0.85). Against the strongest rule-based alternative, the validated value rule with exclusion, which we
designed after seeing failures on these systems while \sut{} was frozen, the model maps six more references and makes two fewer wrong mappings, a difference that we read as a tie.}

\subsection{When validation accepts wrong mappings}
\label{sec:results-soundness}

\emph{Limitations of the path check.}
The held-out inputs contain 28 ambiguous path configurations: an
incorrect entity set's listing prefixes the operation, and the parameter is a path variable.
Four involve an enclosing collection rather than the referenced entity set. The fixed model
avoids errors in all 28: validation accepts 25 correctly and leaves petclinic's three \texttt{petId}
under owners unconfirmed. Of the 134 accepted mappings, 21 satisfy the membership precondition and
are covered by its soundness argument; 5 are non-references violating that precondition; 102 use
the path check, where one listing determines 78 and the model chooses among listings for 24;
and 6 depend on streamer's seeded sample values. No wrong path mapping has occurred under the fixed model since the
path-variable condition was added (Section~\ref{sec:method-protocol}). A remaining risk is a body field sharing a path variable's name, but none occurs
among held-out body or query parameters (0 of 257).
\looseness=-1

\emph{Limitations of membership.}
The membership check accepts five wrong mappings:
two \texttt{type.name} attributes to pettypes using \texttt{cat}; a tag list to tags using the
seeded \texttt{dragons} value at both create and update; and a username-change field to users
using \texttt{alice}. These are method errors rather than label errors: the services create absent
tags, accept a fresh username and ignore the pet-type name. Of 220 non-reference parameters, 215
have observed sample values and five have none. Ten of the 215 values occur in exactly one captured
entity set, including those of the five wrong mappings. The model returns NONE for the other five in the primary run, and validation would have
accepted a proposal naming their sets. One of those five is proposed and accepted twice over ten
runs. The precondition also needs complete capture: on a separate writable Gitea deployment with two thousand
members, stopping before the last pages would falsely give twelve values unique membership, but
reading every page gives none.

\emph{An adversarial proposer.}
We feed the validator every incorrect entity set for each of the 147 references, 380 pairs in all. The
frozen validator rejects 348 and accepts 32 through the path check. Choosing the worst proposal
for each parameter produces errors on the same 28 ambiguous path configurations and leaves the other
119 references unconfirmed. For the 10 non-reference values with unique membership, validation accepts every
proposal naming the set containing the value.

\emph{Errors across repeat runs.}
In the 190 repeat runs, all 88 wrong mappings the method makes involve non-references, and all are
accepted through membership. On the held-out systems, the path check accepts 102 of 102 correctly in every run.
Recall is constant across ten runs on 18 of 19 systems. Ghost's recall varies from 0.786 to 0.929, with
precision 1.000 throughout. The errors involve twelve parameters: petclinic's two
\texttt{type.name} fields; conduit's \texttt{tagList} at create and at update and its two \texttt{username} fields;
Grafana's folder \texttt{uid}; and login credentials on Immich, Directus, Mattermost, Metabase
and NocoDB. Five, on petclinic, conduit and Directus, are wrong in every run, so these systems have no clean run. Two are wrong in nine runs and the other five in one to
seven. Eleven of the 19 systems have no errors in any run.
The analysis excludes the sixteen primary runs and two earlier Grafana runs that predate the
ten-run rule and are recorded separately. That rule, filed before these runs, grades each system
by its worst run. Each system's inputs stay fixed across its runs. Two systems we wrote ourselves
to provoke path errors, on which the fixed model made none, are excluded from all counts and
reported in the artifact.
\looseness=-1

Parameters with unique membership can be identified before a run from the captured values:
70 of 362 held-out parameters with sample values (60 references and 10 non-references), and
121 of 205 on production services, where every parameter has a sample value. Names alone cannot tell which of them are references: \texttt{username} is a
reference on Gitea and Mattermost but a non-reference on conduit.

The absence of errors on references rests on a limited sample. Of the 310 distinct references accepted across the 190 repeat runs, 40 have two or more candidate listing paths, so the model decides, and the 24 on held-out systems are among the 28 ambiguous
path configurations. Since ten runs of one parameter are not ten independent
samples, zero errors on 40 parameters gives an exact one-sided 95\% upper bound of 7.2\%. Section~\ref{sec:threats} gives the per-system bound, because parameters of one system
are not independent either.
\finding{RQ3. Across 190 runs on 19 systems, all wrong mappings involve non-references with unique
membership: twelve parameters in total. Incorrect proposals can also pass the path check, as the
adversarial tests show, although none does under the fixed model.}

\subsection{Audits and interface changes}
\label{sec:results-e2e}
An audit driven by the accepted mappings reproduced the five manual findings and found a sixth.
After the method was frozen, manual probes on six held-out systems found that all thirteen
single-entity lookups rejected missing keys while all five reference filters returned successful
empty responses, the five findings. The added finding is \texttt{GET /api/loans} with a member identifier the
service never issued, which returns 200 and an empty page. The six audited systems (conduit, librarynet, authorbooks, recipemgr, railsblog and
laravelblog) hold 80 of the 134 primary mappings. Of the 80, the audit probed 68 and flagged none of
62 controls, single-entity lookups expected to reject a missing key. The other 12 could not be probed because they are write-body parameters
(10) or path references with no read-only form (2). On conduit the audit flagged 3 of 3 filters, on
librarynet 2 of 2 and on authorbooks 1 of 1, while the other three systems expose none. Of the
controls, 59 returned 404 and laravelblog's 3 returned 500. The audit exercised no wrong mapping,
because the seven wrong mappings across the held-out and production primary runs occur on write
bodies or logins that a read-only audit does not probe. With write access, five would raise false alarms because the
services accept the values, while the two logins reject missing values and would waste a probe.

On Gitea, with eight listings and 35 parameters, including 23 references, the method accepts 15
correct mappings and leaves eight references and one non-reference in the review queue: seven
unconfirmed proposals and the two failed calls. A human reviews the 15 accepted mappings and
resolves the nine queued parameters, rather than classifying all 35. The audit flags the milestone and label
filters of the issue listing, whose documentation says that nonexistent labels and milestones are
discarded~\cite{gitea122src}. Our write probes of issue creation show an inconsistency within one
endpoint: on Gitea 1.22.6, \texttt{POST /repos/\{owner\}/\{repo\}/issues}
rejects a nonexistent assignee with 422 but returns 201 for a nonexistent milestone, which the source
code drops without an error~\cite{gitea122src}. No maintainer has confirmed this, although an issue open on Gitea's
tracker since 2020 records the same endpoint returning 201 while dropping a milestone the caller
cannot set~\cite{gitea11320}.
\looseness=-1

\label{sec:results-evolution}%
Validation maps all 25 references introduced by three real interface changes and alters no existing
mapping. We hold each model proposal at its value in the primary run, so only validation runs again.
Each change is a commit in the system's own history: one adds librarynet's members and loans with
their operations, a later one adds its two filters, and one adds railsblog's comments. Two of the three commits add an entity set, and a new candidate set can change a
membership decision, yet every prior mapping remains. Rerunning the model from scratch on the oldest interface of each system also reproduces
the accepted mapping sets.
\finding{RQ4. Driven by 68 accepted mappings, the audit raises no false alarm on 62 single-entity
controls, reproduces the five manual audit findings and identifies one more. The audit probes none of the seven wrong mappings, which lie on write bodies or logins. Across three
real interface changes, validation maps the introduced references and preserves existing mappings.}

\subsection{Label reliability and human review}
\label{sec:results-human}
Adjudicating the disagreements of three blind re-annotations changed no label, and scoring against
the human annotator's labels leaves the held-out totals unchanged: 129 of 134 accepted mappings are
correct, and 129 of 147 references are mapped. The annotators were two language models, one from a different family than the evaluated model
and one from its own family, and one human. Each independently re-applied the labeling rule to all
367 held-out items. They agreed with the frozen labels on 365, 364 and 363 items, respectively, with pooled Cohen's
$\kappa = 0.991$, $0.987$ and $0.983$~\cite{kappa}. The lowest system-level agreement was
petclinic's 70 of 72 ($\kappa = 0.955$). The 212 non-references that \sut{} leaves unreviewed are
included in this evaluation, and the human agreed with the frozen labels on 218 of 220
non-references. On the 205 production items, the two models agreed on 201 and 199
($\kappa = 0.976$ and $0.965$) and the human on 200. An earlier annotation pass on three systems was not~blind.
\looseness=-1

A second completeness check found 52 missing parameters on petclinic and 8 on
librarynet. The human annotator approved all 60 added items. Before the additions, petclinic had 20 items and librarynet 59, and the method mapped 7 of 10 and 22 of 22 references with no wrong mapping. Two additions reduce petclinic's precision:
the \texttt{type.name} fields mapped through the pet types' unique names rather than their
identifiers.

\subsection{Read-only certification and the strongest verdict}
\label{sec:results-ceiling}
Eleven systems receive a safety evaluation, and the artifact reports the gate's runs on three more
systems below the mapping sample-size requirement. Four held-out
systems, m2m, streamer, librarynet and railsblog, meet the strongest verdict's mapping conditions with precision 1.000, recall above 0.60 and at
least ten references. Streamer has no collection listing to monitor, so it has no gate run.

\begin{table}[t]
\centering
\caption{Safety evidence and worst-of-ten verdict for the eleven systems with a safety evaluation, grouped by verdict, with the registered sample-size rule read strictly.}
\label{tab:subst}
\scriptsize
\setlength{\tabcolsep}{4pt}
\begin{tabular}{@{}lcccl@{}}
\toprule
& \multicolumn{2}{c}{certified safe} & clean & Verdict, \\
\cmidrule(lr){2-3}
System & reads & entity sets & runs & worst of ten \\
\midrule
Gitea       & 16 of 17 & 8 of 8 & 10 of 10 & SUBSTITUTABLE \\
\midrule
librarynet  & \pd{}7 of \pd{}9 & 3 of 4 & 10 of 10 & ASSISTED \\
Ghost       & \pd{}6 of \pd{}9 & 2 of 3 & 10 of 10 & ASSISTED \\
m2m         & \pd{}0 of \pd{}6 & 0 of 2 & 10 of 10 & ASSISTED \\
railsblog   & \pd{}0 of \pd{}4 & 0 of 2 & 10 of 10 & ASSISTED \\
Mattermost  & 15 of 17 & 3 of 4 & \pd{}3 of 10 & ASSISTED \\
Immich      & \pd{}0 of 13 & 0 of 4 & \pd{}1 of 10 & ASSISTED \\
petclinic   & \pd{}4 of \pd{}4 & 4 of 6 & \pd{}0 of 10 & ASSISTED \\
\addlinespace[2.5pt]
NocoDB     & 13 of 13 & 5 of 5 & \pd{}9 of 10 & ASSISTED \\
Grafana    & 18 of 19 & 6 of 6 & \pd{}5 of 10 & ASSISTED \\
Metabase   & \pd{}0 of 20 & 0 of 8 & \pd{}5 of 10 & ASSISTED \\
\bottomrule
\end{tabular}
\\[2pt]\parbox{0.97\columnwidth}{\scriptsize Clean counts error-free runs among ten repeats, excluding the primary run. The last three systems were registered with their thresholds before deployment.}
\end{table}
\label{sec:results-compose}%
In a separate test on the writable Gitea deployment, the gate detects all 36 label creations, deletions and renames in its monitored listing. In a negative control, the gate returns UNSAFE for a GET we added to librarynet that creates a book and passes the three checks. The gate certifies no reads on Immich, whose asset listing
requires POST; m2m, whose tutorials listing changes between reads; railsblog, whose routes all contain
a mutation token; or Metabase, whose
monitored fields reveal no test mutation.

\label{sec:results-verdicts}%
Combining mapping and safety results over the worst of ten runs leaves only Gitea at
SUBSTITUTABLE, the verdict we report. Librarynet and Ghost have no errors in ten of ten
runs, but their safety results use only nine reads each. The scoring engine applies the
ten-item minimum only to mapping and would grade both SUBSTITUTABLE, a known deviation from the
registered rule. Mattermost reaches SUBSTITUTABLE on its primary run, but in seven of ten runs
\sut{} maps \texttt{login\_id} on \texttt{POST /users/login}, an authentication field rather than a reference. The ten-run rule, filed before rerunning,
therefore reduces Mattermost to ASSISTED. NocoDB, Grafana and Metabase reach ASSISTED. A wrong mapping in some run keeps
each from the strongest verdict (Table~\ref{tab:subst}).
\looseness=-1\relax{}
\section{Discussion}
\label{sec:discussion}

\emph{Human review.}
A strictly read-only auditor receives the accepted mappings and a review queue of the parameters
still to decide, but not the safety certification, which needs a controlled write. The review counts measure parameter decisions, not the total effort of preparing an audit.
They exclude supplying listings, populating test data and checking completeness, which remain
necessary even when the mapping is automated.
\looseness=-1\relax{}
\section{Threats to Validity}
\label{sec:threats}

\emph{Construct validity.}
A language-model agent created the labels (Section~\ref{sec:method-protocol}), so they could share
the evaluated model's reasoning errors. The human who re-derived them blind
(Section~\ref{sec:results-human}) is an author. Re-annotation checks labels, not whether every
relevant parameter is included. One label error among Gitea's 15 accepted mappings would
break the item-level reading of conclusion invariance behind our only SUBSTITUTABLE verdict,
although three blind re-annotations support these labels. We adopted that reading, and chose which
systems receive a gate run, after acquiring the held-out systems.

\emph{Internal validity.}
Headline results use \texttt{deepseek-v4-pro}, a hosted model whose version
we do not control~\cite{llmthreats}. Validation reduces this risk
(Section~\ref{sec:results-baseline}): Fig.~\ref{fig:mechanism}(b) measures alternative models, and
the adversarial proposer tests validation independently of the model
(Section~\ref{sec:results-soundness}). Public repositories may
have appeared in model training, which could raise recall without changing those adversarial
results.

The frozen method treats an answer it cannot parse like a failed call: both send the parameter
to the review queue without a proposal and could hide a wrong proposal, which would favor our
results. Calls failed on four items in the reported runs, and validation
rejects every wrong entity set for all four, so these failures hid no error. When the model's API
began failing (HTTP 402), we set aside every run the outage touched and reran the affected
systems, so the reported repeat runs are not the full execution history.
On the held-out systems, the absence of misdirected references does not distinguish the model
from rule-based alternatives. All paired tests in Section~\ref{sec:results-baseline} were chosen after
the runs, unregistered and reported without correction for multiple comparisons. Review found three input defects, and each correction worsened our results.
The production operation subsets were chosen after the method freeze, so the freeze does not cover
that choice.
\looseness=-1

\emph{External validity.}
Most held-out systems are demonstration services. The six production services are case
studies, not a representative sample. Which values have unique membership depends on our seed data, at most 13 members per entity set, and may differ on larger deployments. No reported discrepancy is maintainer-confirmed: others filed the Gitea issue, and we filed
none. No observed sample value is a dangling reference, so that membership-precondition failure is untested. No non-reference occurs as a path parameter, so the path check's false-positive rate
for such inputs is unmeasured. The 40 references whose listing the model chooses
(Section~\ref{sec:results-soundness}) occur in nine of nineteen systems, including
ten on railsblog and nine on conduit. Counting each system as one sample, the exact one-sided 95\% bound on the rate of systems with a
misdirected reference is 14.6\% across nineteen systems and 28.3\% across the nine containing an
ambiguous case. The safety gate detects only
synchronous writes visible in the listings it monitors.
\section{Conclusion}
\label{sec:conclusion}

An existence audit needs to know which entity set each parameter references. \sut{} derives these
mappings through model proposals followed by path or membership checks. Membership is sound under
stated assumptions, while the path check remains a heuristic.
Of the accepted mappings, 129 of 134 are correct on held-out systems
and 115 of 117 on production services. Across 190 runs on 19 systems, no actual reference
is mapped to the wrong entity set under the fixed model. Every error involves a non-reference
whose value happens to match an entity set. An audit driven by the accepted mappings raises no
false alarm on 62 single-entity controls, reproduces the five manual findings and identifies one
more. Across three real interface changes, validation maps all 25 introduced references and alters
no existing mapping.
\looseness=-1

Gitea reaches the strongest verdict, with no error in any of its ten repeat runs.
Shared small-integer identifiers limit recall, and safety certification requires a controlled
write. The model matches the recall of rules given the same evidence and declines to map most
non-references whose value lies in one entity set.
\section*{Data Availability}
The artifact at \url{https://github.com/miaoti/refmap-artifact} carries the implementation, the timestamped freeze, the protocol, and every configuration, label set and reported run.

\bibliographystyle{IEEEtran}
\bibliography{paper}
\end{document}